\documentclass[aps,prl,twocolumn,superscriptaddress]{revtex4-2} 
\usepackage{mathrsfs}
\usepackage{amsfonts}
\usepackage{amsmath}
\usepackage{txfonts}
\usepackage{amssymb}
\usepackage{graphicx,subfigure}
\usepackage{bm}
\usepackage{color}
\usepackage[normalem]{ulem}
\usepackage{dcolumn} 
\usepackage{bbold}
\usepackage[table]{xcolor}
\usepackage{float}
\usepackage{tabularx}
\newcommand{\ket}[1]{|#1\rangle}
\newcommand{\bra}[1]{\langle #1|}

\begin{document}
\title{Quantum Spin Dynamics as Geometry
} 
\author{Vahid Azimi-Mousolou}
\email{Electronic address: vahid.azimi-mousolou@physics.uu.se}
\affiliation{Department of Physics and Astronomy, Uppsala University, Box 516, 
SE-751 20 Uppsala, Sweden}

\author{Alireza Ataei}
\email{Electronic address: aa@math.ku.dk}
\affiliation{Department of Mathematics, Copenhagen University, Denmark}

\author{Olle Eriksson}
\affiliation{Department of Physics and Astronomy, Uppsala University, Box 516, 
SE-751 20 Uppsala, Sweden}
\affiliation{Wallenberg Initiative Materials Science,
WISE, Uppsala University, Box 516, 
SE-751 20 Uppsala, Sweden}


\begin{abstract}
Spin dynamics is conventionally described by the phenomenological Landau–Lifshitz (LL) and Landau–Lifshitz–Gilbert (LLG) equations, formulated within a classical framework. Quantum analogs of these equations have also been introduced through physically motivated constructions [Phys. Rev. Lett. {\bf 110}, 147201 (2013); Phys. Rev. Lett. {\bf 133}, 266704 (2024)], providing important, yet specific descriptions of quantum spin dynamics. Here, we establish a unifying geometric framework for classical and quantum spin dynamics. This framework naturally gives rise to a general hierarchy of nonlinear quantum master equations, within which the quantum LL and quantum LLG equations are recovered as exact descriptions only for two-dimensional Hilbert spaces (qubits). In higher-dimensional systems, however, the underlying geometry reveals additional linearly independent decoherence channels, already in three-dimensional Hilbert spaces (qutrits), that cannot be captured by the existing equations. This geometric formulation provides a foundation for generalized quantum spin dynamics in Hilbert spaces of any dimension and for the theoretical and experimental investigation of unconventional quantum phenomena in quantum materials and devices at the nanoscale and on ultrafast timescales.
It also opens perspectives for applications in quantum optimization and emerging quantum technologies.
\end{abstract}

\maketitle

\textit{Introduction.---}
The dynamics of classical magnetic moments is conventionally described by the Landau–Lifshitz (LL) \cite{LandauLifshitz1935} and Landau–Lifshitz–Gilbert (LLG) \cite{Gilbert2004} equations, which provide equivalent descriptions of magnetization dynamics in magnetic materials. Over the decades, these equations have become cornerstones of modern magnetism, underpinning micromagnetic modeling and atomistic spin dynamics across a wide range of magnetic systems and length scales \cite{Brown1963,Aharoni1996,Evans2014,ErikssonBook2017}. Their broad applicability encompasses diverse phenomena, from magnetic equilibrium and reversal to spin-wave propagation and ultrafast magnetization dynamics \cite{Stanciu2007,Kirilyuk2010,Manchon2019}. At their core, both equations describe the evolution of classical spins through the interplay of precessional motion around the local effective magnetic field and dissipative relaxation toward its direction. Despite their remarkable success, the dissipative terms in these equations were introduced phenomenologically, leaving their underlying physical and geometric origins as important questions.

Despite the classical formulation that often is used to describe magnetisation dynamics, the microscopic degrees of freedom underlying magnetism are fundamentally quantum mechanical. Localized magnetic moments originate from quantum spins, and the classical LL and LLG equations therefore describe effective dynamics of fundamentally quantum degrees of freedom. Establishing the connection between quantum and classical descriptions of spin dynamics is consequently an important question in magnetism \cite{Auerbach1994,KlauderSkagerstam1985}, particularly in the presence of dissipation. While the dissipative dynamics of open quantum systems is commonly described by the Lindblad master equation \cite{BreuerPetruccione,Gorini1976,Lindblad1976}, its conventional linear form does not directly reproduce the nonlinear damping structure of the classical LL and LLG equations. Such magnetic damping can arise from various microscopic mechanisms, e.g. electron hole pair excitations across the Fermi level, Terrahertz radiation, as well as effects from spin–orbit coupling and angular-momentum transfer between spin and orbital degrees of freedom \cite{Kambersky1970,Brataas2012,Manchon2019}. These effects motivate a quantum description that incorporate nonlinear dissipation while retaining the characteristic structure of spin dynamics equations. 

A nonlinear quantum analog of the LL (QLL) equation was introduced by Wieser \cite{Wieser2013,Wieser2015}, followed by a quantum LLG (QLLG) equation \cite{Liu2024} formulated as a nonlinear evolution of the density operator. These developments extend dissipative spin dynamics to the quantum regime \cite{Ataei2026c, Miranda2026} and allow for quantum phenomena, including entanglement and nonlocal spin correlations \cite{Liu2024,azimi2025numerical,mirzaei2025lrei}, with further applications to nonlinear quantum relaxation and ground-state preparation \cite{Ataei2026,EnergyOrdering2026}. Nevertheless, the fundamental geometric principles underlying these approaches that unify classical and quantum spin dynamics within a common framework remain unclear.

From a geometric perspective, classical spin dynamics can be understood as the evolution of a fixed-length spin on a sphere, where precession and dissipative contributions are associated with a pair of complementary geometric structures. Quantum states, however, reside in a richer state space, and their evolution is governed by higher-dimensional geometric constraints \cite{ashtekar1997,bengtsson2017}. This raises the fundamental question of how the geometric structures underlying classical spin dynamics extend to the quantum regime. Here, we develop a unified geometric framework for classical and quantum spin dynamics, in which precessional and dissipative contributions emerge as distinct geometric components of the evolution. This framework naturally gives rise to a general hierarchy of nonlinear quantum master equations and establishes a geometric connection to the classical LL and LLG equations. We show that the previously proposed quantum LL and QLLG equations \cite{Wieser2013,Wieser2015, Liu2024} correspond to particular low-order descriptions within this general framework. Beyond two-dimensional Hilbert spaces (qubits), additional linearly independent decoherence channels arise in higher-dimensional systems, already for three-dimensional Hilbert spaces (qutrits) that cannot be captured by the existing equations. Our results provide a geometric foundation for generalizing quantum spin dynamics to quantum systems with Hilbert spaces of arbitrary dimension.

\textit{Classical Spin Dynamics.---}
A classical dynamical system is described by a vector field on its state space, which governs its time evolution. The LL \cite{LandauLifshitz1935} and LLG \cite{Gilbert2004} equations conserve the magnitude $M$ of each local magnetization vector $\mathbf{M}=M\mathbf{m}$, so that the corresponding unit magnetization vector $\mathbf{m}$ evolves on the unit sphere
\begin{equation}
S^2=\{\mathbf m\in\mathbb R^3:\|\mathbf m\|=1\}.
\end{equation}
To ensure that $\mathbf{m}$ remains on the sphere throughout its evolution, its instantaneous velocity must lie in the corresponding tangent space,
\begin{align}
T_{\mathbf m}S^2
=
\left\{
\mathbf v\in\mathbb R^3:
\mathbf m\cdot\mathbf v=0
\right\}
=
\left\{
\mathbf m\times\mathbf B:
\mathbf B\in\mathbb R^3
\right\},
\label{eq:Ctanspave}
\end{align}
which is the two-dimensional plane perpendicular to $\mathbf m$. 
Given any magnetic vector field $\mathbf B$ and a nonvanishing velocity tangent vector $d\mathbf m$, the sets 
\begin{equation}
\left\{
\mathbf m\times\mathbf B,\ 
\mathbf m\times(\mathbf m\times\mathbf B)
\right\},\qquad
\left\{
d\mathbf m,\ 
\mathbf m\times d\mathbf m
\right\},
\label{TBstates}
\end{equation}
each form an orthogonal basis of the tangent plane $T_{\mathbf m}S^2$. Consequently, any tangent vector can be expressed as a linear combination of the vectors in either basis. In particular, for suitable coefficients $\tilde{\gamma}$, $\lambda$, $\gamma$, and $\alpha$, 
we have
\begin{align}
d\mathbf m
&=
\tilde{\gamma}\mathbf m\times\mathbf B
-
\lambda\mathbf m\times(\mathbf m\times\mathbf B),\nonumber\\
d\mathbf m &=\gamma\mathbf m\times\mathbf B-
\alpha\mathbf m\times d\mathbf m.
\label{eq:LL}
\end{align}
The first expression corresponds to the classical LL equation \cite{LandauLifshitz1935}, whereas the second corresponds to the classical LLG equation \cite{Gilbert2004}. While $\mathbf m\times\mathbf B$ describes precessional motion, $\mathbf m\times(\mathbf m\times\mathbf B)$ and $\mathbf m\times d\mathbf m$ represent dissipative contributions. Since $\|\mathbf m\|=1$ throughout the evolution, the LL and LLG equations are equivalent up to a rescaling of the parameters,
$\gamma=\tilde{\gamma}(1+\alpha^2)$, and
$\alpha\gamma=\lambda(1+\alpha^2)$ \cite{Note-EQLL}.

For a many-body system, magnetization dynamics are described by a set of coupled LL or LLG equations, one for each local magnetic moment. The coupling is mediated by effective local magnetic fields, provided by the spin Hamiltonian of the  system\cite{LandauLifshitz1935,Gilbert2004}. Each magnetic moment evolves on its own local sphere, with its dynamics influenced by the surrounding magnetic moments. Thus, the classical LL and LLG structures are determined by the geometry of the tangent bundle of $S^2$, where the two-dimensional tangent space accommodates only a single dissipative direction.

\textit{Quantum Spin Dynamics.---}
The geometric structure underlying classical spin dynamics admits a natural quantum generalization in terms of homogeneous-space geometry. This follows from the observation that the two-dimensional sphere $S^2$ is a homogeneous space and that magnetization dynamics can be viewed as the evolution of a reference magnetization vector along its corresponding orbit. Explicitly, one can write
\begin{equation}
 S^2\cong
\left\{
\rho(\mathbf m)=
\frac{1}{2}
\left(
I+r\mathbf m\cdot\boldsymbol{\sigma}
\right)
:\mathbf m\in S^2
\right\},
\label{SQRSH}
\end{equation}
for a fixed Bloch-vector length $r\in(0,1]$, corresponding to a constant magnetization magnitude. Here, $\boldsymbol{\sigma}=(\sigma_x,\sigma_y,\sigma_z)$ denotes the vector of Pauli matrices. The eigenvalues of each state $\rho(\mathbf m)$ are $p_\pm=(1\pm r)/2$, and are therefore independent of $\mathbf m$. Thus, $S^2$ is an isospectral manifold of single-qubit states parametrized by the unit vectors $\mathbf m\in\mathbb R^3$.
The unitary group $U(2)$ acts transitively on this manifold by conjugation
\begin{equation}
\rho(\mathbf m)\longmapsto U\rho(\mathbf m)U^\dagger,
\qquad U\in U(2).
\end{equation}
For a given vector $\mathbf m\in S^2$ and the corresponding state $\rho=\rho(\mathbf m)$, the stabilizer subgroup is
\begin{equation}
\operatorname{Stab}(\rho)
=
\left\{
U\in U(2):
U\rho U^\dagger=\rho
\right\}
\cong U(1)\times U(1).
\end{equation}
This shows that the magnetization state space $S^2$ has the homogeneous-space structure
\begin{equation}
\mathcal O:=
\left\{
U\rho_0U^\dagger:U\in U(2)
\right\}
\cong
\frac{U(2)}{U(1)\times U(1)}
\cong
S^2,
\label{eq:qubit_orbit}
\end{equation}
where $\rho_0=\rho(\mathbf m_0)$ is an arbitrary reference state on the isospectral manifold. 

The isospectral manifold $\mathcal O$ provides the natural quantum counterpart of the classical magnetization sphere $S^2$. Accordingly, the motion of a classical magnetization vector $\mathbf m$ on $S^2$ corresponds to the evolution of a single-qubit density matrix $\rho(\mathbf m)$ along a trajectory on the isospectral orbit $\mathcal O$. Both descriptions exhibit an underlying geometric constraint: the fixed length of the classical magnetization is replaced, in the quantum setting, by the preservation of the spectrum of the density matrix. 
This geometric correspondence provides the basis for extending the spin dynamics to general quantum systems of any dimension.

In quantum theory, a quantum state is generally described by a density matrix acting on an $n$-dimensional Hilbert space, with the single-qubit system, $n=2$, being the smallest nontrivial case. In light of the geometric equivalence established in Eq.~\eqref{eq:qubit_orbit}, general quantum spin dynamics can naturally be formulated on isospectral manifolds of density matrices in arbitrary dimensions. 
Specifically, for a given reference density matrix $\rho_0$ acting on an $n$-dimensional Hilbert space $\mathcal H$, this manifold is given by
\begin{equation}
\mathcal O
=
\left\{
U\rho_0U^\dagger:
U\in U(n)
\right\}.
\end{equation}
The unitary group $U(n)$ acts transitively on this manifold by conjugation, $\rho\mapsto U\rho U^\dagger$, so that for any $\rho\in\mathcal O$, its stabilizer (or isotropy) subgroup is 
\begin{equation}
\begin{aligned}
\operatorname{Stab}(\rho)
&=
\left\{
U\in U(n):
U\rho U^\dagger=\rho
\right\}\\
&\cong
U(n_0)\times U(n_1)\times\cdots\times U(n_k).
\label{eq:stablizer}
\end{aligned}
\end{equation}
Here, $n_1,\ldots,n_k$ denote the multiplicities of the distinct positive eigenvalues of $\rho_0$, while $n_0=n-r$, with $r=\operatorname{rank}(\rho_0)$, denotes the multiplicity of the zero eigenvalue. The isospectral manifold thus has the homogeneous-space structure
\begin{equation}
\mathcal O
\cong
\frac{U(n)}{\operatorname{Stab}(\rho)}
\cong
\frac{U(n)}
{U(n_0)\times U(n_1)\times\cdots\times U(n_k)}.
\label{HSR}
\end{equation}
This homogeneous-space structure captures the geometry of the isospectral manifold and provides the natural framework for quantum spin dynamics in finite-dimensional systems.

Following Eq.~\eqref{HSR}, the Lie algebra $\mathfrak{u}(n)$ admits the orthogonal decomposition
\begin{equation}
\mathfrak{u}(n)=\mathfrak{g}\oplus\mathfrak{g}^{\perp},
\end{equation}
where $\mathfrak{g}=
\mathfrak{u}(n_0)\oplus \mathfrak{u}(n_1)\oplus\cdots\oplus \mathfrak{u}(n_k)$ is the Lie algebra of the stabilizer subgroup,
and $\mathfrak{g}^{\perp}$ denotes its orthogonal complement with respect to the Hilbert–Schmidt inner product \cite{HSinnerproduct}. This implies that the tangent space at $\rho\in\mathcal O$ is given by
\begin{align}
T_\rho\mathcal O
&\cong
\frac{\mathfrak{u}(n)}
{\mathfrak{u}(n_0)\oplus \mathfrak{u}(n_1)\oplus\cdots\oplus \mathfrak{u}(n_k)}
\cong
\mathfrak{g}^{\perp}.
\label{eq:tangentspacelie}
\end{align}

To obtain an explicit characterization of the tangent space, we identify the Lie algebra $\mathfrak{u}(n)$ with the space of skew-Hermitian operators, $\mathfrak{u}(n)=i\mathfrak{H}$, where
\begin{equation}
\mathfrak{H}=\{A\in\mathcal B(\mathcal H): A=A^\dagger\}
\end{equation}
denotes the real vector space of Hermitian operators on $\mathcal H$, equipped with the Hilbert--Schmidt inner product \cite{HSinnerproduct}. For $\rho\in\mathcal O$, consider the surjective linear map
\begin{equation}
\operatorname{ad}_\rho:\mathfrak H\longrightarrow T_\rho\mathcal O,
\qquad
\operatorname{ad}_\rho(A)=-i[\rho,A].
\end{equation}
Its kernel, $\mathfrak H_\rho=\ker(\operatorname{ad}_\rho)$, corresponds to the stabilizer Lie algebra $\mathfrak g=i\mathfrak H_\rho$. By the first isomorphism theorem and the orthogonal decomposition $\mathfrak H=\mathfrak H_\rho\oplus\mathfrak H_\rho^\perp$, we obtain
\begin{equation}
\frac{\mathfrak H}{\mathfrak H_\rho}
\cong
\operatorname{ad}_\rho(\mathfrak H_\rho^\perp)
=
T_\rho\mathcal O,
\label{eq:tangentspacead}
\end{equation}
where $\mathfrak H_\rho^\perp$ corresponds to the orthogonal complement of the stabilizer Lie algebra through $\mathfrak g_\rho^\perp=i\mathfrak H_\rho^\perp$.

The above analysis demonstrates that the isospectral manifold $\mathcal O$ is a smooth embedded submanifold of $\mathfrak H$, with tangent spaces explicitly described by Eqs.~\eqref{eq:tangentspacelie} and~\eqref{eq:tangentspacead}. The Hilbert--Schmidt inner product on $\mathfrak H$ induces an inner product on each tangent space, making it a real inner-product space of dimension
\begin{equation}
N=\dim T_\rho\mathcal O
=
n^2-\sum_{j=0}^{k}n_j^2.
\label{eq:TSD}
\end{equation}

The identifications in Eqs.~\eqref{eq:tangentspacelie} and~\eqref{eq:tangentspacead} provide a natural frame for the tangent bundle and a geometric framework for constructing generalized quantum dissipative spin dynamics.
For any $\rho\in\mathcal O$, let $\mathfrak B=\{\mathfrak A_1,\ldots,\mathfrak A_N\}$ be an orthonormal basis of $\mathfrak g^\perp$, with the associated state-dependent Hermitian generators $\{A_1,\ldots,A_N\}\subset\mathfrak H_\rho^\perp$. The corresponding tangent vectors
\begin{equation}
\operatorname{ad}_\rho(A_1),\ldots,\operatorname{ad}_\rho(A_N)
\label{TSLGB}
\end{equation}
then form a basis of $T_\rho\mathcal O$.
Therefore, for any given tangent vector $d\rho$ and Hamiltonian $H$, the tangent vector $\frac{i}{\hbar}[\rho,H]-d\rho$ admits a unique expansion in the basis of Eq.~\eqref{TSLGB} as $\frac{i}{\hbar}[\rho,H]-d\rho=\sum_{j=1}^{N}\kappa_j\operatorname{ad}_\rho(A_j)$, with appropriate real coefficients $\kappa_j$, thereby yielding the equation of motion
\begin{equation}
d\rho
=\frac{i}{\hbar}[\rho,H]+i\sum_{j=1}^{N}\kappa_j[\rho,A_j].
\label{eq:QLLG}
\end{equation}
The dynamics is generally nonlinear in $\rho$, as the generators $A_j\in\mathfrak H_\rho^\perp$ depend on $\rho$. This equation provides a geometric generalization of quantum spin dynamics, which we refer to as quantum dissipative isospectral dynamics (QDID). Its first term describes unitary von Neumann evolution, while the remaining terms represent independent dissipative channels associated with the independent tangent directions of the isospectral manifold. 
In contrast to the classical LL and LLG equations \cite{LandauLifshitz1935, Gilbert2004} and their quantum analogs, the QLL and QLLG equations \cite{Wieser2013,Wieser2015, Liu2024}, QDID admits multiple dissipative channels, with the number set by the isospectral manifold's dimension as in Eq.\ \eqref{eq:TSD}. Further discussion on the classical–quantum correspondence and a procedure for constructing the dissipative basis channels are provided in the End Matter.

Note that, since the right-hand side of Eq.~\eqref{eq:QLLG} always lies in the tangent space $T_\rho\mathcal{O}$, the evolution remains confined to the isospectral manifold $\mathcal{O}$. Consequently, the spectrum of $\rho$ is preserved, ensuring the conservation of its trace, positivity, purity, and R\'enyi entropies,
$S_\delta(\rho)=\frac{1}{1-\delta}\ln\operatorname{Tr}(\rho^\delta),
\ \delta\neq 1$.
In the limit $\delta\to1$, the R\'enyi entropy reduces to the von Neumann entropy, $S(\rho)=-\operatorname{Tr}(\rho\ln\rho)$. Thus, despite the presence of dissipative channels, the dynamics in Eq.~\eqref{eq:QLLG} preserves the spectral information encoded in the density matrix. This distinguishes it from conventional Lindbladian dynamics, which generally does not preserve the spectrum and can lead to irreversible changes in the entropy \cite{BreuerPetruccione,Lindblad1976,Manzano2020}.

The QDID in Eq.~\eqref{eq:QLLG} provides a general and unifying geometric framework for quantum spin dynamics, with the QLL \cite{Wieser2013,Wieser2015} and QLLG \cite{Liu2024} equations emerging as lower-dimensional special cases, as discussed below.

As $T_\rho\mathcal O$ is a linear subspace of $\mathfrak H$, the restriction
$\left.\operatorname{ad}_\rho\right|_{T_\rho\mathcal O}:T_\rho\mathcal O\to T_\rho\mathcal O$
defines a linear operator. Hence, if $X\in T_\rho\mathcal O$ is cyclic for this operator \cite{Halmos1982,Liesen2012,Roman2008}, the associated Krylov subspace coincides with the entire tangent space, i.e.,
\begin{equation}
\mathcal K(\operatorname{ad}_{\rho},X)
=
\operatorname{span}
\left\{
X,\,
\operatorname{ad}_{\rho}(X),\,
\operatorname{ad}_{\rho}^{2}(X),\,
\ldots
\right\}
=
T_\rho\mathcal O.
\end{equation}
Of particular interest are the cases in which either $[\rho,[\rho,H]]$ or $-i[\rho,d\rho]$, for a given Hamiltonian $H$ and velocity $d\rho$, is cyclic. The QDID in Eq.~\eqref{eq:QLLG} then admits the respective expansions
\begin{align}
d\rho
&=\frac{i}{\hbar}[\rho,H]
-\kappa_1[\rho,[\rho,H]] +i\kappa_2[\rho,[\rho,[\rho,H]]]
-\ldots ,\nonumber\\
d\rho
&=\frac{i}{\hbar}[\rho,H]
+i\kappa_1[\rho,d\rho]+\kappa_2[\rho,[\rho,d\rho]]
-\ldots .
\label{eq:QLLGL}
\end{align}
The QLL \cite{Wieser2013,Wieser2015} and QLLG \cite{Liu2024} equations are recovered, respectively, by retaining only the first dissipative term in each expansion. Thus, they emerge as first-order truncations of the generalized QDID, corresponding to particular Krylov subspace representations. The representations in Eq.~\eqref{eq:QLLGL} may also be regarded as extended QLL and QLLG equations.

Beyond these representations, a further physically relevant form of QDID is obtained by projecting the temporal Krylov subspace $\mathcal K(\frac{d}{dt},\rho)$ on the tangent space through $\operatorname{ad}_\rho$. This leads to a representation in terms of successive time derivatives of the state
\begin{equation}
d\rho
=
\frac{i}{\hbar}[\rho,H]
+i\kappa_1[\rho,d\rho]
+i\kappa_2[\rho,d^{2}\rho]
+\ldots.
\label{eq:QLLGHD}
\end{equation}

Although the different formulations of quantum dissipative dynamics in Eqs.~\eqref{eq:QLLGL} and~\eqref{eq:QLLGHD} share the same homogeneous geometric structure 
and are unified within the general QDID framework of Eq.~\eqref{eq:QLLG}, they can nevertheless lead to inequivalent dynamical evolutions \cite{mirzaei2025lrei,Liu2026}. Despite the conceptual differences between QDID and Lindblad dynamics, QDID admits a comparable diversity of dynamical forms, analogous to the various classes of superoperators used to formulate Lindblad dynamics \cite{BreuerPetruccione,Lindblad1976,Manzano2020}.


\begin{figure}[t]
    \centering 
\includegraphics[width=8cm,height=5cm]{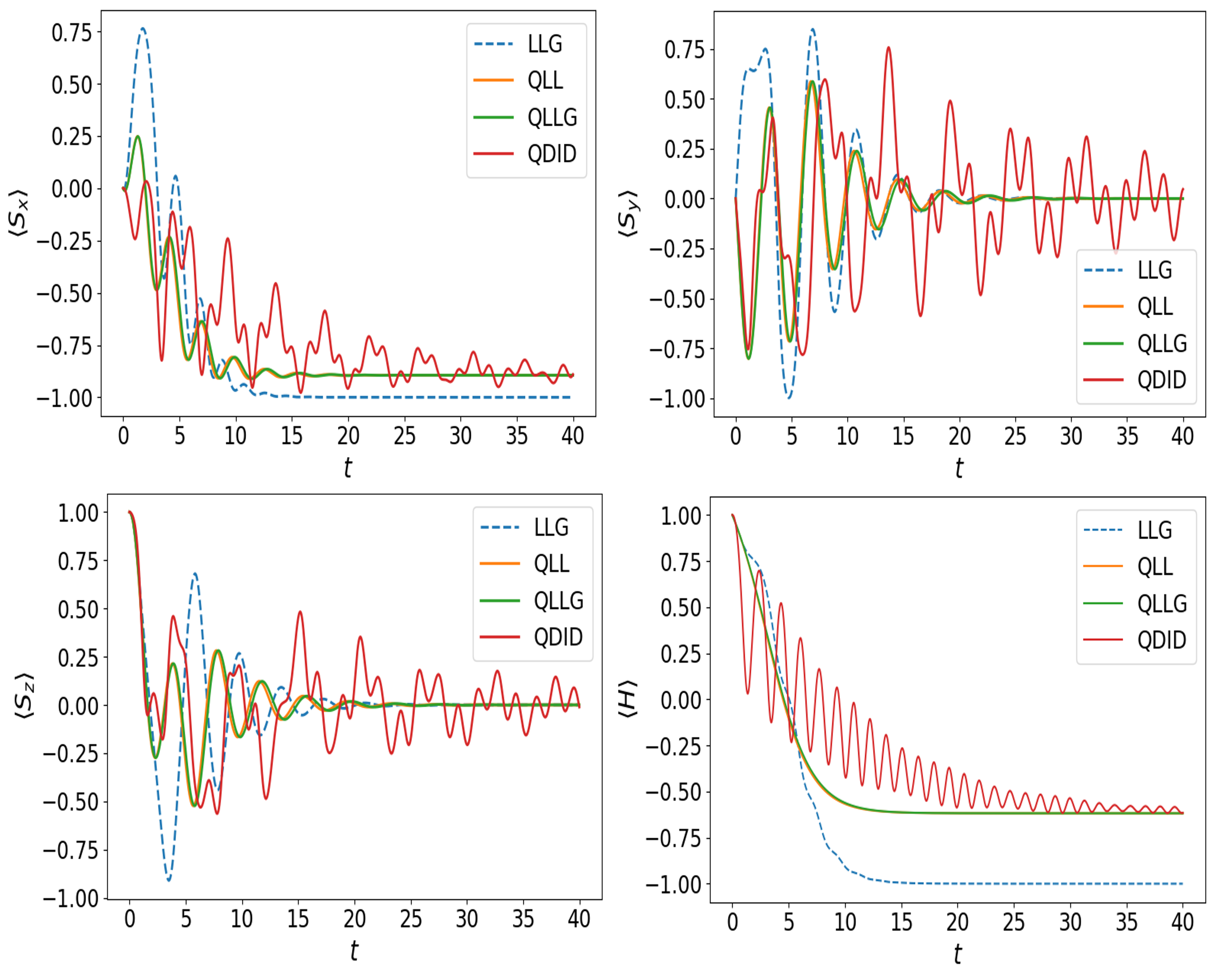}
\caption{Magnetization and energy dynamics under QDID, QLL, QLLG, and classical LLG for a spin-1 (qutrit) system initially in $\ket{\psi_0}=\ket{\uparrow}$. The magnetic field is $\mu\mathbf{B}=(1,0,0)$, the uniaxial anisotropy is $A=1$, and the damping rates are $\kappa_1=0.15$, $\kappa_2=0.4$, and $\kappa_3=0.01$. We use natural units with $\hbar=1$.}
    \label{fig:fig1}
\end{figure}
To illustrate the unconventional quantum phenomena and dynamics accessible within QDID, we simulate this dissipative evolution in systems of interacting qudits, highlighting behaviors beyond the scope of existing quantum and classical spin-dynamics \cite{LandauLifshitz1935, Gilbert2004,Wieser2013,Wieser2013,Wieser2015, Liu2026}.

For a single qubit (spin-$1/2$), the different classical and quantum dissipative formulations yield equivalent dynamics (see End Matter). In higher-dimensional systems, however, even a single qutrit exhibits a richer isospectral geometry and, consequently, a more intricate structure of dissipative channels. For a qutrit ($n=3$) with reference-state eigenvalues $\lambda_j$, $j=1,2,3$, the tangent-space dimension is $N=4$ when two eigenvalues are degenerate, $\lambda_1\neq\lambda_2=\lambda_3$, including the pure-state case, and $N=6$ when all three eigenvalues are distinct. Accordingly, even a single qutrit can support up to three or five linearly independent dissipative channels, respectively.

Consider QDID in Eq.~\eqref{eq:QLLGHD} for an initial pure reference state. The corresponding pure-state solutions, $\rho=\ket{\psi}\bra{\psi}$, with up to first three dissipative terms characterized by damping rates $\kappa_1,\kappa_2,\kappa_3$, satisfy the following nonlinear equation
\begin{equation}
\begin{aligned} & \kappa_3|\dddot{\psi}\rangle +\kappa_2|\ddot{\psi}\rangle + \Bigl( -i+\kappa_1 -3\kappa_3 \langle\dot{\psi}|\dot{\psi}\rangle \Bigr) |\dot{\psi}\rangle \\ 
&+ \left(\frac{1}{\hbar}\left(H - \langle H \rangle\right)  +\kappa_2 \langle\dot{\psi}|\dot{\psi}\rangle  +\kappa_3 \Bigl( \langle\ddot{\psi}|\dot{\psi}\rangle + 2\langle\dot{\psi}|\ddot{\psi}\rangle \Bigr) \right)|\psi\rangle =0, \end{aligned}
\label{eq:PQISD}
\end{equation}
where overdots denote time derivatives. A fundamental distinction arises between the cases $\kappa_2=\kappa_3=0$ (QLLG) and $\kappa_2,\kappa_3\neq0$ (QDID). In the former, the dynamics is first order, with the instantaneous state determining its evolution through the velocity. In the latter, the explicit dependence on the second (acceleration) and third (jerk) time derivatives introduces an intrinsically higher-order, inertial character, making the evolution depend on temporal information beyond the velocity. This distinction renders QDID dynamically inequivalent to the lower-order QLLG, as well as to QLL and the classical LL and LLG dynamics. We show these differences through simulations of a single qutrit and a qubit-dimer below.

{\it Single qutrit}: Consider a single spin-$1$ (qutrit) system described by the Hamiltonian
\begin{equation}
H = \mu \mathbf{B}\cdot\mathbf{S} + A S_z^2,
\end{equation}
where $\mathbf{B}$ is the external magnetic field, $\mu$ is the magnetic-moment, $\mathbf{S}=(S_x,S_y,S_z)$ is the spin-$1$ vector operator, and $A$ characterizes the uniaxial anisotropy that sets the easy axis of magnetism along the $z$ axis.

Figure~\ref{fig:fig1} compares the magnetization and energy dynamics of a qutrit under QDID in Eq.~\eqref{eq:PQISD}, with $\kappa_1,\kappa_2,\kappa_3\neq0$, QLLG with $\kappa_1\neq0$ and $\kappa_2=\kappa_3=0$ \cite{Liu2026}, as well as the corresponding QLL \cite{Wieser2013} and classical LL/LLG dynamics. The initial state is $\ket{\psi_0}=\ket{\uparrow}$, the eigenstate of $S_z$ with eigenvalue $\hbar$. A clear distinction emerges between the first-order QLL and QLLG dynamics and the higher-order QDID dynamics. While QLL and QLLG result in similar dynamical response, exhibiting smooth damped relaxation of the energy and magnetization, QDID in contrast displays pronounced oscillations and a substantially longer-lived response. In particular, its energy undergoes oscillatory relaxation in contrast to the smooth decay observed in QLL and QLLG. These features reflect the explicit dependence of QDID on the second and third time derivatives of the state, which endows the dynamics with an intrinsically higher-order, inertial character. The resulting nontrivial, prolonged oscillatory response is qualitatively consistent with recent experimental observations of inertial magnetization dynamics, in which an additional nutation mode emerges beyond conventional LLG dynamics \cite{De2025}. Moreover, the quantum evolutions correctly capture the true ground-state energy and magnetization, \(\langle H\rangle= (1-\sqrt{5})/2\approx -0.6180\) and \(\langle S_x\rangle=-2/\sqrt{5}\approx -0.8944\), respectively. In contrast, classical LLG predicts the asymptotic values \(E_{\mathrm{c}}=-1\) and \(m_x=-1\), failing to capture the actual values and the fluctuations. 

\begin{figure}[h]
\centering 
\includegraphics[width=4.5cm,height=3cm]{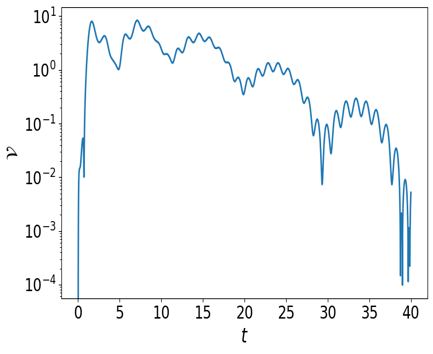}
\caption{The volume of
$\mathcal{V}=\det\left\{d\rho, i[\rho,d\rho],\ i[\rho,d^{2}\rho],\ i[\rho,d^{3}\rho]\right\}\ne 0$,
indicating the independence of the different dissipative contributions in QDID dynamics shown in Fig.~\ref{fig:fig1}.}
\label{fig:fig2}
\end{figure}

Figure~\ref{fig:fig2} illustrates the linear independence of the three dissipative contributions in QDID along the evolution shown in Fig.~\ref{fig:fig1}. This is geometrically reflected in the nonzero volume spanned by the three dissipative channels, highlighting their distinct contributions to the dynamics \cite{Note-valume}.

{\it Qubit-dimer}: The effects of the additional higher-order dissipative terms in QDID, beyond those in QLL and QLLG, become even more pronounced and distinct in a two-qubit system. We consider a coupled pair of spin-$\frac{1}{2}$ particles (qubit-dimer) described by the Hamiltonian
\begin{equation}
H= J \mathbf{S}_1 \cdot \mathbf{S}_2
+\mu\mathbf{B} \cdot\left(\mathbf{S}_1+ \mathbf{S}_2 \right)
+\mathbf{D} \cdot\left(\mathbf{S}_1\times\mathbf{S}_2 \right),
\end{equation}
where $J$ is the Heisenberg exchange coupling strength and $\mathbf{D}$ is the Dzyaloshinskii–Moriya interaction (DMI) vector. 

\begin{figure}[h]
\centering 
\includegraphics[width=4.5cm,height=3cm]{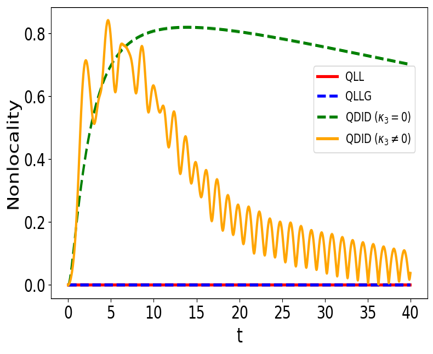}
\caption{Two-qubit non-locality (entanglement) dynamics under QDID, QLLG, and QLL for the pure initial state $\ket{\psi_0}=\ket{\uparrow\uparrow}$ in the absence of DMI, $\mathbf{D}=0$. The damping rates are $\kappa_1=0.15$, $\kappa_2=0.4$, and $\kappa_3=0.01$, whenever relevant, with $\mu\mathbf{B}=(1,0,0.3)$ and $J=\pm1$.}
\label{fig:fig3}
\end{figure}

Figure~\ref{fig:fig3} compares the two-qubit nonlocality (entanglement) dynamics \cite{Note-nonlocality, Horst2013} under QDID, QLLG, and QLL, starting from the pure product state $\ket{\psi_0}=\ket{\uparrow\uparrow}$. In the absence of DMI, the dynamics is identical for the ferromagnetic and antiferromagnetic cases. QLL and QLLG preserve the initial separability, yielding vanishing nonlocality throughout the evolution. In contrast, QDID generates substantial nonlocality and entanglement, highlighting the distinct contributions of the higher-order dissipative terms. In particular, for $\kappa_3=0$, the nonlocality increases rapidly to a maximum, followed by a slow, monotonic relaxation. The inclusion of the third-order dissipative term (i.e. using $\kappa_3\neq0$) leads to pronounced oscillations accompanied by faster entanglement decay. These results demonstrate how higher-order dissipative terms can qualitatively reshape entanglement dynamics, giving rise to nontrivial oscillatory behavior and distinct relaxation profiles.

\begin{figure}[h]
\centering 
\includegraphics[width=8cm,height=5cm]{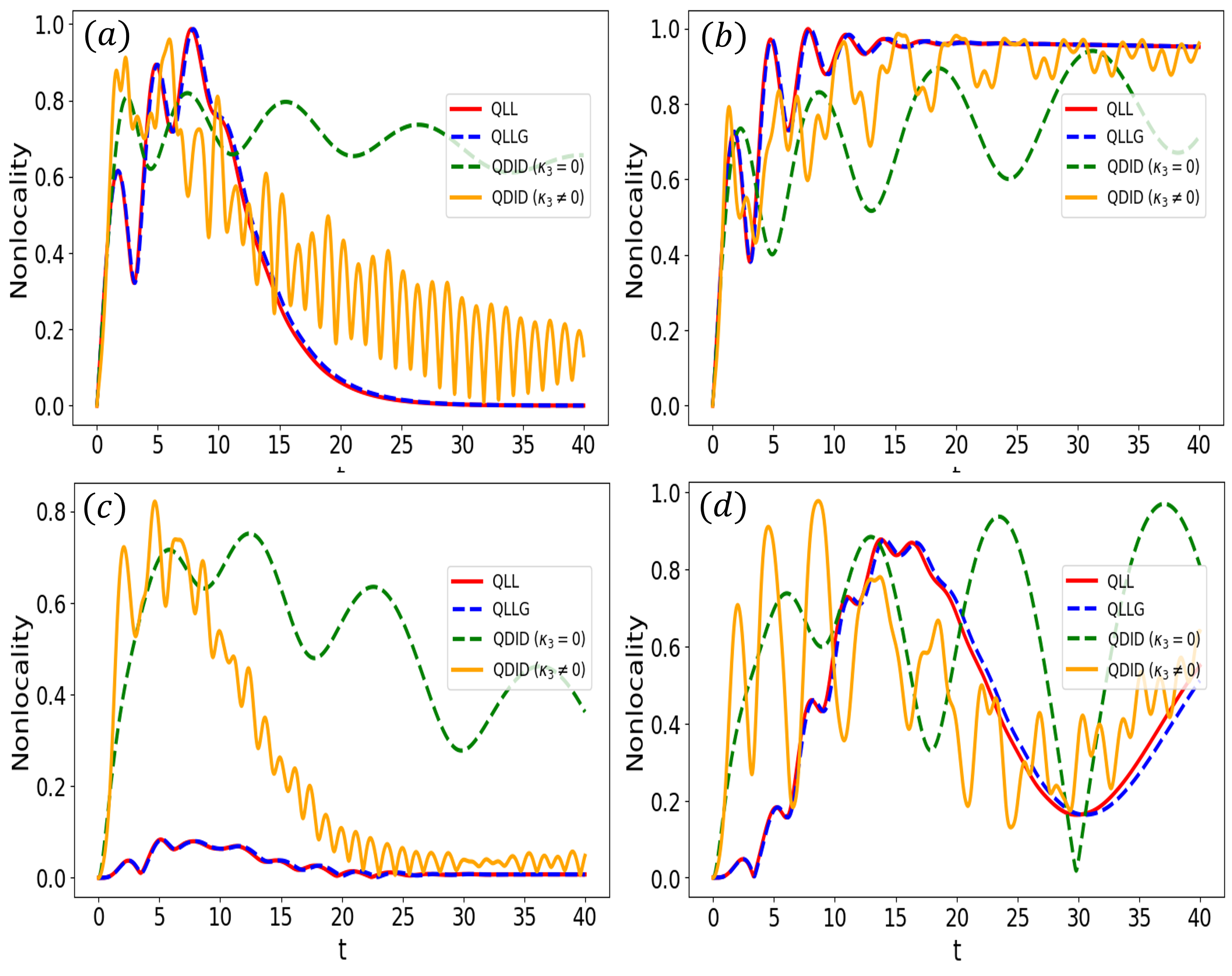}
\caption{Two-qubit non-locality (entanglement) dynamics under QDID, QLLG, and QLL for the pure initial state $\ket{\psi_0}=\frac{\ket{\uparrow\uparrow}+\ket{\uparrow\downarrow}}{\sqrt{2}}$. The damping rates are $\kappa_1=0.15$, $\kappa_2=0.4$, and $\kappa_3=0.01$, whenever applicable, with $\mu\mathbf{B}=(1,0,0.3)$. The upper panels correspond to $\mathbf{D}=0$, while the lower panels correspond to $\mathbf{D}=0.3\mathbf{e}_z$, with $J=\pm1$. The left panels show the ferromagnetic regime ($J<0$), whereas the right panels show the antiferromagnetic regime ($J>0$).}
\label{fig:fig4}
\end{figure}

The dynamics of quantum systems depends not only on the underlying dynamical equations but also on the initial conditions and Hamiltonian parameters. Figure~\ref{fig:fig4} examines the two-qubit nonlocality (entanglement) dynamics under QDID, QLLG, and QLL for different initial states and DMI strengths. In contrast to Fig.~\ref{fig:fig3}, the results of Fig.~\ref{fig:fig4} reveal a strong dependence of the entanglement dynamics on the magnetic regime. An initial state different from that considered in Fig.~\ref{fig:fig3} gives rise to qualitatively distinct dynamics in the ferromagnetic and antiferromagnetic regimes, even in the absence of DMI. This highlights the nontrivial interplay between the initial state and the underlying Hamiltonian. Finite DMI further modifies the dynamics, introducing additional features that depend on its strength, the initial state, and the Hamiltonian parameters. Overall, these results further demonstrate the distinct contributions of the different dissipative terms in QDID, QLLG, and QLL to quantum spin dynamics, with their effects shaped by the interplay between the Hamiltonian parameters, the initial conditions, and the respective magnetic regimes.

\textit{Conclusion.---} We have established a unified geometric framework for classical and quantum spin dynamics based on their respective isospectral state orbits, which are identified with homogeneous manifolds.
The tangent spaces provide the natural setting for general quantum evolution, yielding a hierarchy of nonlinear quantum master equations with distinct dissipative contributions.
Within this hierarchy, the QLL and QLLG equations emerge as low-order descriptions, while additional linearly independent dissipative channels arise beyond single-qubit systems, already in qutrits. The Krylov-space representations further establish distinct hierarchies of dynamical descriptions, each with its own intrinsic inertial character.
Our simulations of a single qutrit and a qubit-dimer demonstrate that these additional contributions can substantially reshape magnetization and energy relaxation, as well as generate nontrivial entanglement and nonlocal dynamics. These results establish a geometric foundation for quantum spin dynamics beyond conventional first-order formulations and open a route toward exploring dissipative quantum dynamics in systems of arbitrary dimension, with direct implications for quantum experiments at atomic length and time scales, quantum information processing, quantum optimization, and emerging quantum technologies.

\textit{Acknowledgments.---} The authors would like to acknowledge the support of the Swedish Research Council (VR), The Knut and Alice Wallenberg Foundation (WISE and project 2026.0057), eSSENCE and STandUPP,

\vspace{5pt}
\onecolumngrid

\begin{center}
\vspace{10pt}
\textbf{End Matter}
\end{center}
\vspace{10pt}
\twocolumngrid

\section{Classical-quantum geometric correspondence}

The commutator provides a natural noncommutative analogue of the cross product. Indeed, the commutator defines the Lie bracket on matrix Lie algebras. For Hermitian operators, it is convenient to introduce the adjoint action, defined as $\operatorname{ad}_A(B):=-i[A,B]$, which preserves Hermiticity and induces a real Lie algebra structure on the space of Hermitian operators. In the single-qubit setting, this analogy becomes particularly explicit through the Pauli matrix representation: the adjoint action of one Hermitian operator on another corresponds precisely to the cross product of their associated three-dimensional vectors. Namely, consider two general Hermitian single-qubit operators,
\begin{equation}
    A=a_0 I+\mathbf{a}\cdot\boldsymbol{\sigma},
    \qquad
    B=b_0 I+\mathbf{b}\cdot\boldsymbol{\sigma},
\end{equation}
where $\mathbf{a},\mathbf{b}\in\mathbb{R}^3$ and
$\boldsymbol{\sigma}=(\sigma_x,\sigma_y,\sigma_z)$ denotes the
vector of Pauli matrices.
Using the Pauli matrix commutation relations,
\begin{equation}
    [\sigma_i,\sigma_j]
    =2i\sum_k\epsilon_{ijk}\sigma_k,
\end{equation}
the adjoint action becomes
\begin{align}
    \operatorname{ad}_A(B)=-i[A,B]=-i[\mathbf{a}\cdot\boldsymbol{\sigma},
    \mathbf{b}\cdot\boldsymbol{\sigma}]=2(\mathbf{a}\times\mathbf{b})
      \cdot\boldsymbol{\sigma}.
\end{align}
Thus, $\operatorname{ad}_A(B)$ can be regarded as a quantum analogue of the cross product, encoding the noncommutative structure of quantum observables \cite{Hall2015,Holm2009,Sakurai2020}.

In the context of spin dynamics, for a single-qubit Hamiltonian $H=\mathbf B\cdot\boldsymbol{\sigma}$ and a density matrix $\rho(\mathbf m)$ given in Eq.~\eqref{SQRSH}, with the magnetization vector defined as the expectation value of the spin vector operator, $\mathbf M:=\langle\rho\boldsymbol{\sigma}\rangle=r\mathbf m$, we obtain
$\operatorname{ad}_{\rho}(H)
\leftrightarrow
\mathbf{m}\times\mathbf{B}$,
$\operatorname{ad}_{\rho}
\big(\operatorname{ad}_{\rho}(H)\big)
\leftrightarrow
\mathbf{m}\times
(\mathbf{m}\times\mathbf{B})$, and
$\operatorname{ad}_{\rho}(\dot{\rho})
\leftrightarrow\mathbf{m}\times\dot{\mathbf{m}}$.

In light of this analogy and the underlying homogeneous geometric structure of the dynamical state spaces established above, the classical--quantum correspondence of dissipative spin dynamics can be summarized as follows.\\

\begin{tabular}{c|c}
\textbf{Classical (LL/LLG)} & \textbf{Quantum (QDID)}\\
\hline
\\
$\mathbf m\in S^2$ & $\rho\in \mathcal O$\\
$S^2\cong \frac{U(2)}{U(1)\times U(1)}$ &
$\mathcal O\cong \frac{U(n)}{
U(n_0)\times U(n_1)\times\cdots\times U(n_k)}$\\
$\operatorname{Stab}(\mathbf m)
\cong
U(1)\times U(1)$&
$\operatorname{Stab}(\rho)
\cong
U(n_0)\times U(n_1)\times\cdots\times U(n_k)$
\\
$T_{\mathbf m}S^2
\cong[\mathfrak{u}(1)\oplus\mathfrak{u}(1)]^{\perp}$ &
$T_\rho\mathcal O\cong [\mathfrak{u}(n_0)\oplus\mathfrak{u}(n_1)\oplus\cdots\oplus\mathfrak{u}(n_k)]^{\perp}$\\
$\mathbf m\times\cdot$ &
$\operatorname{ad}_\rho(\cdot)=-i[\rho,\cdot]$\\
$d\mathbf m,\;\mathbf m\times d\mathbf m$ &
$\operatorname{ad}_\rho(A_1),\,
\ldots,\,
\operatorname{ad}_\rho(A_N)$
\end{tabular}

\section{Dissipative basis channels}
The homogeneous structure of the dynamical quantum state space, the block-diagonal structure of the stabilizer subgroups, and the orthogonality of the tangent space to the stabilizer algebra imply that the dissipative channels are associated with the off-diagonal blocks relative to the stabilizer decomposition. These off-diagonal blocks are not preserved under QDID dynamics, providing a general procedure for constructing the dissipative basis channels.
 
For a given Hilbert space of dimension $n$, consider the spectral decomposition
\begin{equation}
\rho_0=U\Lambda U^\dagger,
\end{equation}
where
\begin{equation}
\Lambda=\operatorname{diag}(\lambda_0=0,\lambda_1,\cdots,\lambda_k)
\end{equation}
is diagonal, with distinct positive eigenvalues $\lambda_j$ of multiplicity $n_j$. The dimension of the tangent spaces, determined solely by the homogeneous-space structure of the isospectral manifold, is
\begin{equation}
\dim(T_\rho\mathcal O)=N
=n^2-\sum_j n_j^2=2\sum_{l<j}n_ln_j.
\end{equation}  
The latter expression shows that the tangent spaces are characterized by off-diagonal blocks that mix distinct eigenspaces of the reference state under the QDID evolution.  

The construction of the tangent space $T_\rho\mathcal O$ is intrinsic and independent of the choice of Hilbert-space basis. Nevertheless, working in the eigenbasis of $\rho_0$ is convenient, as the stabilizer and its orthogonal complement then admit a particularly simple description.
Let $\{|j\rangle\}$ denote an orthonormal eigenbasis of $\rho_0$, such that
\begin{equation}
\rho_0=\sum_j\lambda_j|j\rangle\langle j|.
\end{equation}
For each pair of eigenbasis vectors $|j\rangle$ and $|k\rangle$ associated with distinct eigenvalues, define
\begin{align}
X_{jk}
&=\frac{1}{\sqrt2}(E_{jk}+E_{kj}),\quad
Y_{jk}
=\frac{-i}{\sqrt2}(E_{jk}-E_{kj}),
\end{align}
where $E_{jk}=|j\rangle\langle k|$ are the matrix units. These generators form an orthonormal basis of $\mathfrak g^\perp$. Their associated tangent vectors,
\begin{equation}
\operatorname{ad}_\rho(X_{jk})
=-i[\rho,X_{jk}],
\qquad
\operatorname{ad}_\rho(Y_{jk})
=-i[\rho,Y_{jk}],
\end{equation}
form a basis for the tangent space $T_\rho\mathcal O$ and define independent dissipative channels. In this basis, the QDID in Eq.~\eqref{eq:QLLG} reads
\begin{equation}
d\rho
=\frac{i}{\hbar}[\rho,H]
+\sum_{\substack{0\leq j<k\leq N}}
i
\kappa_{jk}^{x}[\rho,X_{jk}]
+\sum_{\substack{0\leq j<k\leq N}}
i\kappa_{jk}^{y}[\rho,Y_{jk}].
\end{equation}

Note that each operator $E_{jk}$ acts as a transition (jump) operator between distinct eigenspaces, which can also be viewed as an energy-raising or energy-lowering transition depending on the ordering of the associated energy expectation values $\langle j|H|j\rangle$ and $\langle k|H|k\rangle$. Consequently, $X_{jk}$ and $Y_{jk}$ can be interpreted as independent dissipative channels associated with the position- and momentum-like quadratures of the corresponding transition.

\section{Equivalent dynamics in a single-qubit system}
For a two-dimensional Hilbert space, corresponding to a single qubit or spin-$\frac{1}{2}$ system, the tangent space associated with any nonconstant (i.e., not proportional to the identity) reference state has dimension $N=2$. In this case, the nonvanishing pairs of vectors ${d\rho,,-i[\rho,d\rho]}$ and ${i[\rho,H],,-[\rho,[\rho,H]]}$ each form an orthogonal basis for the tangent space. Consequently, any tangent vector, and hence the equation of motion, can be uniquely expressed in either basis as
\begin{equation}
d\rho
=
i\eta[\rho,H]+i\zeta[\rho,d\rho]
=
i\tilde{\eta}[\rho,H]
-\tilde{\zeta}[\rho,[\rho,H]],
\end{equation}
where the real coefficient pairs $(\eta,\zeta)$ and $(\tilde{\eta},\tilde{\zeta})$ are related by the change-of-basis matrix between the two bases.
Up to a rescaling and normalization of the Hamiltonian parameters, this expression recovers the dissipative quantum spin equations of motion discussed in Refs.~\cite{Wieser2013, Wieser2015,Liu2024}. Thus, the QLL \cite{Wieser2013,Wieser2015} and QLLG \cite{Liu2024} equations are exact descriptions of the QDID dynamics only for single-qubit systems.

Moreover, in view of the identification of the classical magnetization state space with the corresponding single-qubit state space in Eq.~\eqref{SQRSH}, together with the classical–quantum correspondence established above, QDID describes dynamics equivalent to the classical LL/LLG dynamics in single-qubit systems. Thus, unconventional dynamics emerge beyond the single-qubit (spin-$\frac{1}{2}$) setting.

\begin{thebibliography}{99}
\bibitem{Note-EQLL} The dynamical equations in Eq. \eqref{eq:LL} can be expressed in terms of any pair of (orthogonal) basis vectors spanning the tangent space $T_{\mathbf m}S^2$. The corresponding expansion coefficients are related to those in the LL and LLG formulations in Eq. \eqref{eq:LL} through an appropriate change of basis.
\bibitem{HSinnerproduct} Hilbert–Schmidt inner product is defined as $\langle A,B\rangle=\operatorname{tr}(A^{\dagger}B)$, for any operators $A$ and $B$.
\end{thebibliography}
\end{document}